\documentclass[letterpaper]{article}
\usepackage{aaai2027}
\usepackage[hyphens]{url}
\usepackage{graphicx}
\usepackage{natbib}
\usepackage{caption}
\usepackage{booktabs}

\usepackage{amsmath}
\usepackage{amssymb}
\usepackage{multirow}

\title{SAFIB: Spectral Adaptive Fusion with Information Bottleneck for Incomplete Multimodal Recommendation}
\author{
    Lei Zhang\textsuperscript{\rm 1},
    Sangqi Zhu\textsuperscript{\rm 1},
    Jianxin Zhang\textsuperscript{\rm 1},
    Yuanyuan Ge\textsuperscript{\rm 1},\\
    Haipeng Yang\textsuperscript{\rm 1},
    Fubo Sun\textsuperscript{\rm 1},
    Hongke Zhao\textsuperscript{\rm 2},
    Likang Wu\textsuperscript{\rm 3}\corresponding
}
\affiliations{
    \textsuperscript{\rm 1}School of Computer Science and Technology, Anhui University, Hefei, China\\
    \textsuperscript{\rm 2}Laboratory of Computation and Analytics of Complex Management Systems (CACMS), Tianjin University\\
    \textsuperscript{\rm 3}Institute for Embodied Intelligence, Tianjin University\\
    zl@ahu.edu.cn, \{e125211012, e24301183\}@stu.ahu.edu.cn\\
    geyuanyg@163.com, haipengyang@126.com, \{hongke, wulk\}@tju.edu.cn
}

\begin{document}

\maketitle

\begin{abstract}
Multimodal recommender systems enhance collaborative recommendation by exploiting visual and textual content signals, yet item modalities are frequently incomplete in real-world scenarios due to sensor failures, limited annotations and privacy constraints. Existing incomplete-modality methods mitigate performance degradation mainly via feature completion or invariant representation learning. However, they typically operate on holistic modality embeddings and fail to characterize the uneven reliability of fine-grained spectral components under missing conditions, leaving semantic misalignment and cross-modal noise largely underexplored. To address these limitations, we propose SAFIB, a spectral adaptive fusion framework regularized by a frequency-domain information bottleneck. SAFIB decomposes graph-enhanced multimodal representations into modality-wise spectral bands, where frequency components of different orders capture semantic signals at distinct granularities. To improve robustness, we introduce spectral band masking with consistency regularization to reduce the model's sensitivity to unstable frequency components. We further design an adaptive fusion module coupled with frequency-domain information bottleneck regularization, which adaptively emphasizes informative bands while suppressing excessive amplification of redundant and noisy signals. A cross-modal spectral alignment objective is also employed to enforce frequency-wise semantic consistency across modalities. Extensive experiments on three real-world datasets under both missing-modality and cold-start settings demonstrate that SAFIB consistently outperforms state-of-the-art multimodal and incomplete-modality baselines.
\end{abstract}

\section{Introduction}
With the surge of multimodal content in e-commerce, short video platforms, and social media, users are increasingly exposed to items described through diverse modalities such as product images, textual descriptions, videos, and reviews \cite{zhouComprehensiveSurveyMultimodal2023, yangReviewbasedMultiintentionContrastive2023, hanModalityMatchesModality2022, heClickThroughRatePrediction2021}. To mitigate information overload and help users discover relevant items, recommender systems leverage collaborative signals or rich item content to model user preferences and generate more accurate recommendations \cite{deldjooRecommenderSystemsLeveraging2020, liuSemanticGuidedFeatureDistillation2023, wangGenerativeRecommendationNextgeneration2024, weiLightGTLightGraph2023, zhao2026rational, zhao2025collaborative}. Despite these advances, multimodal recommender systems (MRSs) often face modality incompleteness due to sensor malfunctions, limited annotations, or privacy constraints \cite{liGeneratingFairnessModalityDiffused2025, malitestaWeReallyNeed2024}. Many existing multimodal recommendation models suffer from performance degradation or even fail when confronted with missing modalities \cite{kimDisentanglingGeneratingModalities2025, liGeneratingFairnessModalityDiffused2025}. This frequent occurrence poses a substantial challenge to the robustness and practical applicability of MRSs in real-world deployments \cite{baiMultimodalityInvariantLearning2024, chenI3MRecInvariantLearning2025}.

To mitigate the impact of missing modalities, a growing body of studies has explored incomplete modality recommendation \cite{ganhorMultimodalSingleBranchEmbedding2024, liGeneratingFairnessModalityDiffused2025, linContrastiveIntraInterModality2023, liRobustMultimodalRecommendation2026, malitestaDealingMissingModalities2024}. Data sparsity is a longstanding concern in recommendation \cite{mao2024cross}; removing items with incomplete modality information \cite{parthasarathyTrainingStrategiesHandle2021} further aggravates this issue. Recent methods generally follow two directions. Completion-based methods reconstruct or impute missing features through autoencoder-based generation \cite{kimDisentanglingGeneratingModalities2025}, feature propagation \cite{malitestaDealingMissingModalities2024}, clustering-based hypergraph convolution, or cross-modal transport \cite{linContrastiveIntraInterModality2023}. Representation-based methods instead learn modality-invariant embeddings that remain effective across modality-availability patterns \cite{baiMultimodalityInvariantLearning2024, chenI3MRecInvariantLearning2025}, thereby reducing sensitivity to missingness.

Although existing methods have shown promising performance, we identify two major gaps. \textbf{Gap 1}: Existing incomplete modality methods mainly address missingness through feature completion or invariant learning in the original representation space \cite{baiMultimodalityInvariantLearning2024, chenI3MRecInvariantLearning2025}. They overlook missingness-induced discrepancies among internal components, causing corresponding ID, visual, and textual signals to encode inconsistent semantic directions. Such fine-grained semantic misalignment cannot be explicitly identified or corrected in the original representation space. \textbf{Gap 2}: Existing incomplete modality methods typically fuse representations at the modality level \cite{chenI3MRecInvariantLearning2025}. Without modeling component reliability and task relevance, indiscriminate fusion may propagate perturbations from missing modalities, causing noisy signals to be overemphasized and informative signals from other modalities to be diluted. This cross-modal noise propagation produces unstable representations under different missing modality patterns. Therefore, we argue that modality information is not uniformly distributed, as different spectral components exhibit distinct semantic roles and reliability levels. Lower-frequency components tend to preserve smoother and more stable collaborative semantics, whereas higher-frequency components retain localized and modality-sensitive variations \cite{yangFITMMAdaptiveFrequencyAware2025, yangStructuredSpectralReasoning2025}. Frequency-domain multimodal modeling further indicates that spectral components contain both universal modality patterns and modality-specific noise \cite{ongSpectrumbasedModalityRepresentation2025}. Under modality missingness, the reliability of these components may therefore vary substantially. Incomplete multimodal recommendation should move beyond indiscriminate aggregation of available information and instead adaptively emphasize informative frequency components while limiting the propagation and amplification of noisy signals across modalities.

To address these limitations, we propose SAFIB, a spectral adaptive fusion framework regularized by a frequency-domain information bottleneck. From a representation-learning perspective, our approach reformulates incomplete multimodal recommendation as robust representation learning in the spectral space. To achieve this goal, we first construct graph-enhanced representations for ID, visual, and textual signals and perform modality-wise spectral decomposition to obtain fine-grained spectral bands. This decomposition exposes cross-modal semantic discrepancies at the component level. During training, we introduce band-level spectral perturbation with a representation-consistency objective, which reduces the model's reliance on brittle frequency components and improves robustness to modality missingness. Furthermore, we design an information bottleneck-guided adaptive fusion module that reweights spectral bands according to their task relevance while constraining capacity expansion, thereby limiting cross-modal noise propagation and improving robustness to modality missingness. Finally, a cross-modal spectral alignment loss is introduced to enforce frequency-wise semantic consistency across modalities and mitigate fine-grained semantic misalignment.

Our contributions are summarized as follows:
\begin{itemize}
    \item We propose SAFIB, a novel spectral framework for incomplete multimodal recommendation. It reformulates representation-based missing modality recommendation as robust representation learning in the spectral space, enabling fine-grained modeling of frequency components with different semantic granularities and reliability levels. 
    \item We introduce an adaptive fusion module with a frequency-domain information bottleneck. This enables SAFIB to adaptively allocate capacity across spectral bands, emphasize informative components, and limit cross-modal noise propagation and amplification under varying missing modality patterns.
    \item We have conducted extensive experiments on three real-world datasets, demonstrating the effectiveness and robustness of our method.
\end{itemize}

\section{Related Work}

\subsection{Multimodal Recommender Systems}
Multimodal recommender systems incorporate visual and textual features to enhance collaborative recommendation. Early methods such as VBPR \cite{heVBPRVisualBayesian2016} extend matrix factorization with visual features, while graph-based methods such as MMGCN \cite{weiMMGCNMultimodalGraph2019}, GRCN \cite{weiGraphRefinedConvolutionalNetwork2020}, LATTICE \cite{zhangMiningLatentStructures2021}, and LGMRec \cite{guoLGMRecLocalGlobal2024} propagate modality-aware signals over user--item or item--item graphs. Beyond recommendation, recent studies have explored graph-structured modeling and graph--language alignment \cite{guan2025attention, liu2025multi}. Recent self-supervised methods further improve recommendation representation learning through cross-modal regularization or generative reconstruction \cite{taoSelfSupervisedLearningMultimedia2023, zhouBootstrapLatentRepresentations2023, zhang2025gdiffmae}. Recent studies have explored multimodal recommendation in the frequency domain. FITMM \cite{yangFITMMAdaptiveFrequencyAware2025} incorporates the information bottleneck principle into frequency-domain multimodal fusion, while SSR \cite{yangStructuredSpectralReasoning2025} introduces structured spectral reasoning to model dependencies across frequency bands. However, these methods do not explicitly address incomplete-modality recommendation or evaluate stability across controlled missing modality patterns. Building on this line of work, SAFIB targets missing modality robustness by preserving reliable spectral information as modalities become incomplete.
\subsection{Missing Modality-Aware Recommender Systems}
Missing modality-aware recommender systems aim to maintain robust recommendation when item modality information is incomplete. Existing methods mainly follow two directions. Completion-based approaches reconstruct or propagate missing modality features before recommendation. DGMRec \cite{kimDisentanglingGeneratingModalities2025} disentangles modality-general and modality-specific factors for feature generation, MoDiCF \cite{liGeneratingFairnessModalityDiffused2025} uses modality-conditioned diffusion for iterative completion, TFGI \cite{malitestaTrainingFreeGraph2026} propagates observed features over item graphs, and GRE-MC \cite{liRobustMultimodalRecommendation2026} retrieves graph neighbors to enhance modality completion. Representation-based approaches, such as MILK \cite{baiMultimodalityInvariantLearning2024} and I$^3$-MRec \cite{chenI3MRecInvariantLearning2025}, learn modality-invariant representations to reduce sensitivity to availability patterns. However, they generally regularize holistic modality embeddings in the original representation space. In contrast, SAFIB decomposes graph-enhanced representations into spectral bands and adaptively controls band-level information flow, enabling fine-grained control of components with different reliability under modality missingness.

\begin{figure*}[t]
    \centering
    \includegraphics[width=\textwidth]{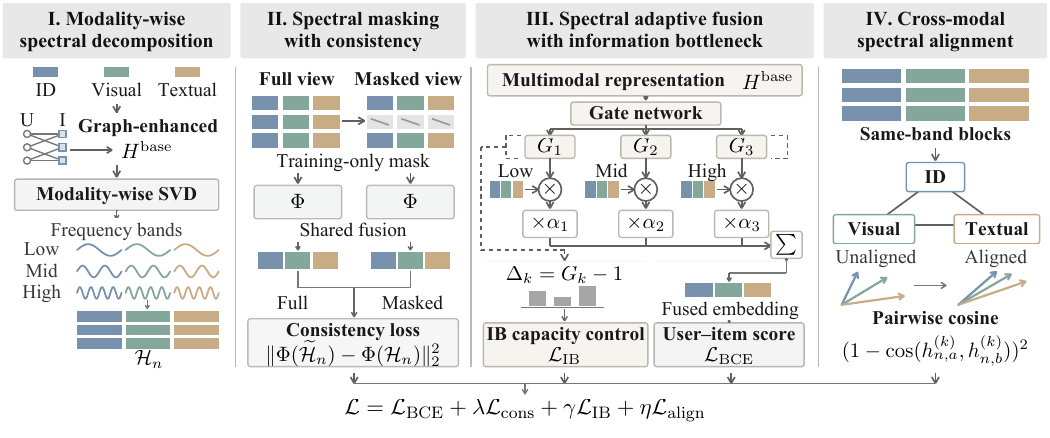}
    \caption{Overview of SAFIB, which combines modality-wise spectral decomposition, band-level consistency learning, cross-modal alignment, and information-bottlenecked adaptive fusion.}
    \label{fig:safib-framework}
\end{figure*}

\section{Method}

SAFIB models modality missingness at the spectral granularity where semantic roles and reliability vary non-uniformly. As illustrated in Figure~\ref{fig:safib-framework}, it addresses fine-grained semantic discrepancies through modality-wise spectral decomposition and cross-modal alignment, improves stability through band masking with consistency learning, and limits noise amplification through information bottleneck-guided adaptive fusion.

\subsection{Problem Definition}
Let $\mathcal{U}$ and $\mathcal{I}$ denote the sets of users and items, respectively, and let $N=|\mathcal{U}|+|\mathcal{I}|$ denote the total number of nodes in the user--item graph. Let $\mathbf{R}\in\{0,1\}^{|\mathcal{U}|\times|\mathcal{I}|}$ be the implicit-feedback matrix, where $R_{ui}=1$ indicates an observed interaction between the user $u$ and the item $i$. Each item may be associated with features from multiple modalities. In this paper, we consider visual and textual modalities $m\in\mathcal{M}=\{v,t\}$, with feature matrices $\mathbf{X}^{m}\in\mathbb{R}^{|\mathcal{I}|\times d_m}$ for the modality $m$, where missing modality features are initialized with their mean values. Given $\mathbf{R}$, $\{\mathbf{X}^{m}\}_{m\in\{v,t\}}$ and the corresponding modality availability pattern, our goal is to learn robust user and item representations and predict the preference score $\hat{y}_{ui}$ for each user--item pair under missing modality conditions.

\subsection{Modality-Wise Spectral Decomposition}
Holistic modality embeddings provide no explicit unit for locating missingness-induced semantic discrepancies. To make such discrepancies observable and controllable, SAFIB first constructs graph-enhanced ID, visual, and textual representations and then decomposes them into modality-wise spectral bands. Given the raw modality features, we begin by constructing modality-specific initial representations:
\begin{equation}
\begin{aligned}
\mathbf{E}_{i}^{m}
&=\operatorname{MLP}_{m}(\mathbf{X}^{m}),
&& m\in\{v,t\};\\
\mathbf{H}_{m}^{(0)}
&=\operatorname{Norm}\!\left(
[\mathbf{E}_{u}^{m};\mathbf{E}_{i}^{m}]
\right),
&& m\in\{\mathrm{id},v,t\},
\end{aligned}
\end{equation}
where $\mathbf{E}_{u}^{m}\in\mathbb{R}^{|\mathcal{U}|\times d_0}$ for $m\in\{\mathrm{id},v,t\}$ and $\mathbf{E}_{i}^{\mathrm{id}}\in\mathbb{R}^{|\mathcal{I}|\times d_0}$ are learnable embeddings. For $m\in\{v,t\}$, $\mathbf{E}_{i}^{m}\in\mathbb{R}^{|\mathcal{I}|\times d_0}$ denotes the item representation obtained by projecting the raw modality features into the shared latent space using $\operatorname{MLP}_{m}(\cdot)$. The operator $\operatorname{Norm}(\cdot)$ denotes row-wise $\ell_2$ normalization.

To inject collaborative structure, we independently propagate the ID, visual, and textual representations over the user--item graph:
\begin{equation}
\mathbf{H}_{m}^{(\ell)}
=
\left(\mathbf{D}_{ui}^{-\frac{1}{2}}\mathbf{A}_{ui}\mathbf{D}_{ui}^{-\frac{1}{2}}\right)
\mathbf{H}_{m}^{(\ell-1)},\quad \ell=1,\ldots,L,
\end{equation}
where $\mathbf{A}_{ui}$ and $\mathbf{D}_{ui}$ denote the adjacency and degree matrices, respectively. The graph-enhanced representation of each modality is obtained by layer aggregation:
\begin{equation}
\mathbf{H}_{m}
=
\frac{1}{L+1}\sum_{\ell=0}^{L}\mathbf{H}_{m}^{(\ell)}.
\end{equation}
This yields $\mathbf{H}_{\mathrm{id}},\mathbf{H}_{v},\mathbf{H}_{t}\in\mathbb{R}^{N\times d_0}$, each containing modality-specific embeddings for both users and items.

To further disentangle multi-scale semantics, we apply SVD-based frequency decomposition to each modality \cite{yangFITMMAdaptiveFrequencyAware2025}, enabling an interpretable and orthogonal projection into frequency subspaces:
\begin{equation}
\mathbf{H}_{m}^{(k)}
=
\mathbf{U}_{m,\mathcal{F}_{k}}
\mathbf{\Sigma}_{m,\mathcal{F}_{k}}
\mathbf{V}_{m,\mathcal{F}_{k}}^{\top},
\end{equation}
where $\{\mathcal{F}_{k}\}_{k=1}^{M}$ partitions the singular components into nearly equal contiguous groups according to descending singular-value order. We then concatenate the three modalities before fusion and within each band:
\begin{equation}
\mathbf{H}^{\mathrm{base}}
=[\mathbf{H}_{\mathrm{id}}\|\mathbf{H}_{v}\|\mathbf{H}_{t}],\;
\mathbf{H}^{(k)}
=[\mathbf{H}_{\mathrm{id}}^{(k)}\|\mathbf{H}_{v}^{(k)}\|\mathbf{H}_{t}^{(k)}].
\end{equation}
Both representations lie in $\mathbb{R}^{N\times d}$, where $d=3d_0$. For each node $n\in\mathcal{U}\cup\mathcal{I}$, its band-wise representation is:
\begin{equation}
\mathcal{H}_{n}
=
[\mathbf{h}_{n}^{(1)};\ldots;\mathbf{h}_{n}^{(M)}]
\in\mathbb{R}^{M\times d},
\end{equation}
where $\mathbf{h}_n^{(k)}$ is the corresponding row of $\mathbf{H}^{(k)}$. Since decomposition is performed after graph propagation, each band contains both collaborative signals and modality semantics. These bands provide the units for subsequent reliability modeling, adaptive fusion, and information bottleneck capacity allocation.

\subsection{Spectral Band Masking with Consistency Training}
Spectral decomposition makes component-level structure observable, but does not by itself prevent the recommender from relying on bands whose reliability changes under modality missingness. Because missing visual or textual signals may perturb spectral bands unevenly, standard training can overfit to predictive yet brittle components, yielding unstable representations across modality-availability patterns.

We therefore randomly mask spectral-band representations for individual nodes during training and enforce consistency between full- and masked-spectrum representations. By perturbing the structured spectral units defined above, this objective discourages dependence on any single band and preserves the fused representation when individual components become unreliable.

For each user or item representation, we sample a binary mask variable:
\begin{equation}
m_{n,k}\sim \mathrm{Bernoulli}(1-\pi), \quad k=1,\ldots,M,
\end{equation}
where $\pi$ is the band mask rate. The masked band representation is computed as:
\begin{equation}
\tilde{\mathcal{H}}_{n}
=
\frac{\mathbf{m}_{n}\odot \mathcal{H}_{n}}{1-\pi},
\end{equation}
where $\mathbf{m}_n=[m_{n,1},\ldots,m_{n,M}]^\top$ is broadcast along the feature dimension of each spectral band. To stabilize learning under spectral perturbations, we encourage the representation computed from the masked view to match that of the full-spectrum view:
\begin{equation}
\mathcal{L}_{cons}
=
\frac{1}{N}\sum_{n=1}^{N}
\mathbb{E}_{\mathbf{m}_n}
\left[
\left\|
\Phi(\tilde{\mathcal{H}}_n)-\Phi(\mathcal{H}_n)
\right\|_2^2
\right],
\end{equation}
where $\Phi(\cdot)$ denotes the adaptive fusion module described in the next subsection. The masked branch is used only during training. At inference, SAFIB applies the fusion module to the unmasked spectral representation.

\subsection{Spectral Adaptive Fusion with Information Bottleneck}

\paragraph{Adaptive Gate Fusion}
Consistency learning improves stability under spectral perturbations, but stable bands may still differ substantially in task relevance. Direct aggregation therefore risks overemphasizing residual noisy components. We address this limitation through node-wise adaptive spectral fusion.

Let $\mathbf{H}^{(k)}\in\mathbb{R}^{N\times d}$ denote the $k$-th band representation matrix of all user and item nodes, and let $\mathbf{H}^{\mathrm{base}}\in\mathbb{R}^{N\times d}$ denote the corresponding graph-enhanced representation before band fusion. We compute a residual gate for each spectral band:
\begin{equation}
\mathbf{G}_{k}
=
\mathbf{1}+\rho\cdot\sigma(\mathbf{H}^{\mathrm{base}}\mathbf{w}_{k}+b_k),
\quad \rho\geq 0,
\end{equation}
where $\mathbf{G}_{k}\in\mathbb{R}^{N\times 1}$, $\rho$ is a nonnegative learnable gate scale, $\mathbf{w}_k$ and $b_k$ are projection parameters, and $\sigma(\cdot)$ is the sigmoid function. Global band weights are parameterized as $\alpha_k=\sigma(\theta_k)$. The gated band and fused representations are:
\begin{equation}
\mathbf{Z}^{(k)}
=
\mathbf{G}_{k}\odot\mathbf{H}^{(k)},
\qquad
\mathbf{H}^{\mathrm{fused}}
=
\sum_{k=1}^{M}
\alpha_k
\mathbf{Z}^{(k)}.
\end{equation}
Unlike conventional modality-level fusion, the proposed mechanism allocates node-specific importance across spectral bands, allowing SAFIB to emphasize task-relevant components. However, adaptive gating alone does not explicitly constrain the simultaneous amplification of multiple bands, potentially causing redundant capacity expansion and noise propagation.

\paragraph{Information Bottleneck-Guided Capacity Control}
To address this issue, we introduce information bottleneck-guided capacity control to constrain excessive amplification while retaining task-relevant information. To formulate this control, we define the nonnegative amplification increment relative to the identity gate as $\boldsymbol{\Delta}_k=\mathbf{G}_k-\mathbf{1}\geq\mathbf{0}$. Setting $\boldsymbol{\Delta}_{k}=\mathbf{0}$ recovers the deterministic identity baseline $\mathbf{Z}_{0}^{(k)}=\mathbf{H}^{(k)}$. To motivate a tractable capacity regularizer, we consider the following auxiliary Gaussian channel:
\begin{equation}
\overline{\mathbf{Z}}^{(k)}
=\mathbf{G}_{k}\odot\mathbf{H}^{(k)}+\boldsymbol{\epsilon}^{(k)},
\quad
\overline{\mathbf{Z}}_{0}^{(k)}
=\mathbf{H}^{(k)}+\boldsymbol{\epsilon}^{(k)},
\end{equation}
where $\boldsymbol{\epsilon}^{(k)}$ is independent Gaussian noise with zero mean. This auxiliary channel is used only to quantify the capacity induced by amplification.

The preceding SVD decomposes each modality representation into ordered orthogonal subspaces, providing structured units for subsequent band-wise gating and capacity analysis. Since orthogonality does not imply statistical independence, we adopt a separable approximation that ignores cross-band dependencies. Under this approximation, the input cost and recommendation utility of band $k$, measured relative to the identity baseline, are:
\begin{equation}
\begin{array}{@{}l@{\;}c@{\;}l@{}}
\mathcal{C}_{k}^{\mathrm{in}}
&=&I(\overline{\mathbf{Z}}^{(k)};\mathbf{H}^{(k)})
-I(\overline{\mathbf{Z}}_{0}^{(k)};\mathbf{H}^{(k)}),\\
\mathcal{J}_{k}^{\mathrm{rec}}
&=&I(\overline{\mathbf{Z}}^{(k)};\mathbf{Y})
-I(\overline{\mathbf{Z}}_{0}^{(k)};\mathbf{Y}),
\end{array}
\end{equation}
where $\mathbf{Y}$ denotes the recommendation target, $\mathcal{C}_{k}^{\mathrm{in}}$ measures the additional input information introduced beyond the identity baseline, and $\mathcal{J}_{k}^{\mathrm{rec}}$ measures the corresponding task-relevant gain. Following the information bottleneck principle, we formalize their desired trade-off through the following idealized allocation:
\begin{equation}
\max_{\{\mathbf{G}_{k}\}_{k=1}^{M}}
\sum_{k=1}^{M}\mathcal{J}_{k}^{\mathrm{rec}}
\quad
\mathrm{s.t.}
\quad
\sum_{k=1}^{M}\mathcal{C}_{k}^{\mathrm{in}}\le \mathcal{B}.
\end{equation}
Based on Equation (14), we construct a trainable surrogate objective in which the recommendation loss promotes task utility and a gate-increment penalty controls capacity expansion. To motivate this penalty, we collect the band-wise increments as $\boldsymbol{\Delta}=[\boldsymbol{\Delta}_1,\ldots, \boldsymbol{\Delta}_M]\in\mathbb{R}^{N\times M}$. For a local scalar characterization within band $k$, assume $h_{n,k}\sim\mathcal{N}(0,\sigma_{h,k}^{2})$ and $\epsilon_{n,k}\sim\mathcal{N}(0,\sigma_{\epsilon,k}^{2})$ are independent, and define $\gamma_k=\sigma_{h,k}^{2}/\sigma_{\epsilon,k}^{2}$. Conditioning on the learned local gate and treating its nonnegative increment $\Delta_{n,k}$ as a deterministic scalar, the auxiliary input-capacity increment is:
\begin{equation}
\mathcal{C}_{n,k}^{\mathrm{in}}(\Delta_{n,k})
=
\frac{1}{2}\log
\frac{1+\gamma_k(1+\Delta_{n,k})^2}{1+\gamma_k}.
\end{equation}
For $\gamma_k>0$, this expression increases monotonically with $\Delta_{n,k}$. Motivated by this monotonic relation, we use the following soft, coupled surrogate because the mutual-information increments are intractable to estimate:
\begin{equation}
\begin{aligned}
\mathcal{L}_{IB}
=&\;
\lambda_1\frac{1}{N}\|\boldsymbol{\Delta}\|_{F}^{2} \\
&+
\lambda_2\frac{1}{N}\sum_{n=1}^{N}
\|\boldsymbol{\Delta}_{n,:}\|_2
\left(\sum_{k=1}^{M}[\Delta_{n,k}-\phi]_+\right),
\end{aligned}
\end{equation}
where $[x]_+=\max(x,0)$, and $\lambda_1$, $\lambda_2$, and $\phi$ control the bottleneck strength and tolerance. The first term controls the overall increment magnitude whereas the second penalizes above-threshold increments more strongly when several bands of the same node are jointly amplified. Combined with the recommendation objective, this surrogate discourages capacity expansion that is unsupported by task utility, thereby limiting the amplification of redundant or noisy components.

\subsection{Cross-modal Spectral Alignment Loss}
Although spectral decomposition exposes component-level structure, modality missingness may cause ID, visual, and textual signals within the same band to encode inconsistent semantic directions. We therefore introduce a cross-modal spectral alignment loss to align modality-specific blocks within each band and mitigate fine-grained semantic misalignment.

Recall that $\mathbf{H}^{(k)}=[\mathbf{H}_{\mathrm{id}}^{(k)}\|\mathbf{H}_{v}^{(k)}\|\mathbf{H}_{t}^{(k)}]$. Let $\mathbf{h}_{n,a}^{(k)}$ denote the modality-$a$ block of node $n$ in band $k$, where $a\in\{\mathrm{id},v,t\}$, and let $\mathcal{B}^{\star}$ collect the user and positive-item nodes in the current mini-batch. The alignment loss is:
\begin{equation}
\mathcal{L}_{align}
=
\sum_{k=1}^{M}
\sum_{n\in\mathcal{B}^{\star}}
\sum_{(a,b)\in\mathcal{P}}
\left(
1-\cos(\mathbf{h}_{n,a}^{(k)},\mathbf{h}_{n,b}^{(k)})
\right)^2,
\end{equation}
where $\mathcal{P}$ denotes the set of modality pairs, i.e., $\{(\mathrm{id},v),(\mathrm{id},t),(v,t)\}$. This loss encourages ID, visual, and textual signals within the same frequency band to be aligned for both users and items, reducing modality-specific deviations introduced by missing modalities.
\begin{table*}[!t]
\centering
\small
\setlength{\tabcolsep}{3pt}
\begin{tabular}{@{}cc|cccc|cccc|cccc@{}}
\toprule
\multicolumn{2}{c|}{Dataset} & \multicolumn{4}{c|}{Baby} & \multicolumn{4}{c|}{Sports} & \multicolumn{4}{c}{Clothing} \\
\multicolumn{2}{c|}{Metric} & R@20 & R@50 & N@20 & N@50 & R@20 & R@50 & N@20 & N@50 & R@20 & R@50 & N@20 & N@50 \\
\midrule
\multirow{3}{*}{\rotatebox{90}{CF}} & BPR & 0.0541 & 0.0997 & 0.0234 & 0.0326 & 0.0623 & 0.1047 & 0.0284 & 0.0371 & 0.0277 & 0.0445 & 0.0128 & 0.0161 \\
  & LightGCN & 0.0689 & 0.1257 & 0.0299 & 0.0414 & 0.0793 & 0.1302 & 0.0356 & 0.0459 & 0.0466 & 0.0730 & 0.0211 & 0.0263 \\
  & LayerGCN & 0.0819 & 0.1412 & 0.0357 & 0.0477 & 0.0913 & 0.1489 & 0.0404 & 0.0521 & 0.0550 & 0.0880 & 0.0246 & 0.0312 \\
\midrule
\multirow{13}{*}{\rotatebox{90}{\shortstack{Multimodal\\Recommenders}}} & VBPR & 0.0316 & 0.0590 & 0.0135 & 0.0191 & 0.0304 & 0.0527 & 0.0135 & 0.0181 & 0.0191 & 0.0326 & 0.0086 & 0.0113 \\
  & MMGCN & 0.0570 & 0.1033 & 0.0235 & 0.0329 & 0.0447 & 0.0829 & 0.0193 & 0.0270 & 0.0286 & 0.0523 & 0.0117 & 0.0164 \\
  & GRCN & 0.0644 & 0.1173 & 0.0280 & 0.0387 & 0.0818 & 0.1357 & 0.0370 & 0.0480 & 0.0507 & 0.0838 & 0.0220 & 0.0286 \\
  & DualGNN & 0.0694 & 0.1240 & 0.0305 & 0.0415 & 0.0796 & 0.1295 & 0.0356 & 0.0458 & 0.0491 & 0.0767 & 0.0224 & 0.0279 \\
  & FREEDOM & 0.0779 & 0.1356 & 0.0337 & 0.0455 & 0.0825 & 0.1402 & 0.0372 & 0.0489 & 0.0544 & 0.0894 & 0.0244 & 0.0313 \\
  & SLMRec & 0.0681 & 0.1121 & 0.0306 & 0.0395 & 0.0919 & 0.1484 & 0.0427 & 0.0541 & 0.0614 & 0.0971 & 0.0281 & 0.0352 \\
  & BM3 & 0.0817 & 0.1442 & 0.0350 & 0.0476 & 0.0990 & 0.1589 & 0.0439 & 0.0561 & 0.0626 & 0.0985 & 0.0282 & 0.0354 \\
  & LGMRec & 0.0841 & 0.1468 & 0.0371 & 0.0498 & 0.0938 & 0.1537 & 0.0423 & 0.0544 & 0.0672 & 0.1080 & 0.0301 & 0.0382 \\
  & MGCN & 0.0836 & 0.1415 & 0.0367 & 0.0484 & 0.0983 & \underline{0.1618} & 0.0440 & 0.0569 & \underline{0.0738} & \underline{0.1155} & \underline{0.0331} & \underline{0.0414} \\
  & SMORE & 0.0838 & 0.1439 & 0.0363 & 0.0485 & 0.0928 & 0.1523 & 0.0422 & 0.0543 & 0.0717 & 0.1138 & 0.0325 & 0.0409 \\
  & SSR & \underline{0.0908} & \underline{0.1539} & \underline{0.0390} & \underline{0.0518} & 0.0933 & 0.1573 & 0.0415 & 0.0544 & 0.0724 & 0.1149 & 0.0329 & \underline{0.0414} \\
  & FITMM & 0.0888 & 0.1515 & 0.0385 & 0.0512 & \underline{0.1001} & 0.1604 & \underline{0.0458} & \underline{0.0581} & 0.0702 & 0.1106 & 0.0320 & 0.0401 \\
  & TimeMM & 0.0802 & 0.1397 & 0.0337 & 0.0457 & 0.0914 & 0.1483 & 0.0417 & 0.0532 & 0.0595 & 0.0968 & 0.0266 & 0.0340 \\
\midrule
\multirow{4}{*}{\rotatebox{90}{\shortstack{MMA\\RSs}}} & I$^3$-MRec & 0.0776 & 0.1323 & 0.0332 & 0.0442 & 0.0820 & 0.1401 & 0.0362 & 0.0480 & 0.0601 & 0.0966 & 0.0269 & 0.0342 \\
  & TFGI & 0.0805 & 0.1424 & 0.0350 & 0.0475 & 0.0725 & 0.1217 & 0.0330 & 0.0430 & 0.0480 & 0.0773 & 0.0220 & 0.0278 \\
  & DGMRec & 0.0873 & 0.1526 & 0.0382 & 0.0514 & 0.0995 & 0.1586 & 0.0450 & 0.0570 & 0.0627 & 0.0998 & 0.0273 & 0.0347 \\
  & GRE-MC & 0.0870 & 0.1499 & 0.0372 & 0.0499 & 0.0972 & 0.1611 & 0.0435 & 0.0564 & 0.0729 & 0.1147 & 0.0329 & 0.0412 \\
\midrule
  & SAFIB & \textbf{0.0940} & \textbf{0.1608} & \textbf{0.0406} & \textbf{0.0542} & \textbf{0.1074} & \textbf{0.1705} & \textbf{0.0484} & \textbf{0.0612} & \textbf{0.0763} & \textbf{0.1208} & \textbf{0.0345} & \textbf{0.0434} \\
\bottomrule
\end{tabular}
\caption{Overall performance comparison under the missing-modality setting. The best and runners-up are marked in bold and underlined, respectively.}
\label{tab:overall}
\end{table*}
\subsection{Prediction and Optimization}
SAFIB predicts user--item interaction probabilities using the final user and item representations produced by adaptive spectral fusion. For each user $u$ and item $i$, the interaction score is computed as:
\begin{equation}
\hat{y}_{ui}=\mathbf{h}_{u}^{\top}\mathbf{h}_{i},
\quad
\hat{p}_{ui}=\sigma(\hat{y}_{ui}),
\end{equation}
where $\hat{p}_{ui}$ denotes the predicted interaction probability.

For each observed interaction, we sample negative items and construct labeled user--item pairs. Let $\mathcal{Y}_{\mathcal{B}}=\{(u,i,y)\}$ denote the labeled pairs in a mini-batch, where $y\in\{0,1\}$ indicates whether the interaction is observed. The recommendation loss is the binary cross-entropy loss:
\begin{equation}
\begin{aligned}
\mathcal{L}_{BCE}
=&
-\frac{1}{|\mathcal{Y}_{\mathcal{B}}|}
\sum_{(u,i,y)\in\mathcal{Y}_{\mathcal{B}}}
\Big[
y\log\hat{p}_{ui} \\
&\quad+
(1-y)\log(1-\hat{p}_{ui})
\Big].
\end{aligned}
\end{equation}

The final objective combines the recommendation loss with three spectral regularizers: the frequency-domain information bottleneck loss $\mathcal{L}_{IB}$, the spectral band masking consistency loss $\mathcal{L}_{cons}$, and the cross-modal spectral alignment loss $\mathcal{L}_{align}$:
\begin{equation}
\mathcal{L}
=
\mathcal{L}_{BCE}
+
\lambda\mathcal{L}_{cons}
+
\gamma\mathcal{L}_{IB}
+
\eta\mathcal{L}_{align},
\end{equation}
where $\lambda$, $\gamma$, and $\eta$ control the strengths of the consistency, information bottleneck, and cross-modal alignment regularizers, respectively.

\section{Experiments}
\subsection{Experimental Setup}
\paragraph{Datasets.}
Following prior work \cite{linGUMEGraphsUser2024, weiMultiModalSelfSupervisedLearning2023}, we use the Amazon Baby, Sports, and Clothing datasets under the 5-core setting. The Amazon datasets contain image and text modalities. Modality features in Amazon datasets are extracted using the same pretrained models following \cite{zhouMMRecSimplifyingMultimodal2023}. 

\paragraph{Missing Modality Setting.}
Similar to other missing modality-aware recommender systems \cite{ganhorMultimodalSingleBranchEmbedding2024, kimDisentanglingGeneratingModalities2025}, we introduce settings where missing modalities are present. For datasets with two modalities, items were evenly divided such that 1/3 of items have 0, 1, or 2 missing modalities. The specific missing modality is randomly selected for each item.

\paragraph{Compared Methods.}
To ensure fair comparisons, we evaluated SAFIB against 20 baselines, including 3 traditional CF models, 13 multimodal RSs, and 4 missing modality-aware RSs.
\begin{itemize}
    \item \textbf{Traditional CF Models}: BPR \cite{rendleBPRBayesianPersonalized}, LightGCN \cite{heLightGCNSimplifyingPowering2020a}, LayerGCN \cite{zhouLayerrefinedGraphConvolutional2022}.
    \item \textbf{Multimodal Recommender Systems}: VBPR \cite{heVBPRVisualBayesian2016}, MMGCN \cite{weiMMGCNMultimodalGraph2019}, GRCN \cite{weiGraphRefinedConvolutionalNetwork2020}, DualGNN \cite{wangDualGNNDualGraph2023}, FREEDOM \cite{zhouTaleTwoGraphs2023}, SLMRec \cite{taoSelfSupervisedLearningMultimedia2023}, BM3 \cite{zhouBootstrapLatentRepresentations2023}, LGMRec \cite{guoLGMRecLocalGlobal2024}, MGCN \cite{yuMultiViewGraphConvolutional2023}, SMORE \cite{ongSpectrumbasedModalityRepresentation2025}, SSR \cite{yangStructuredSpectralReasoning2025}, FITMM \cite{yangFITMMAdaptiveFrequencyAware2025}, TimeMM \cite{yangTimeMMTimeasOperator2026}.
    \item \textbf{Missing Modality-Aware Recommender Systems}: I$^3$-MRec \cite{chenI3MRecInvariantLearning2025}, TFGI \cite{malitestaTrainingFreeGraph2026}, DGMRec \cite{kimDisentanglingGeneratingModalities2025}, GRE-MC \cite{liRobustMultimodalRecommendation2026}.
\end{itemize}

\paragraph{Evaluation Metrics.}
We split each dataset into training, validation, and test sets with an 8:1:1 ratio following \cite{guoLGMRecLocalGlobal2024}. For evaluation, we employ the widely used Recall@K and NDCG@K metrics with K = 20 and 50. We denote Recall and NDCG as R and N, respectively.

\paragraph{Implementation Details.}
We implement SAFIB and all baselines in PyTorch \cite{paszkePyTorchImperativeStyle2019}. We adopt Adam \cite{kingmaAdamMethodStochastic2017} as the optimizer. The embedding dimension and the projected multimodal feature dimension are fixed to 64. For SAFIB, we search the learning rate over $\{10^{-2},10^{-3},10^{-4},10^{-5}\}$. The number of spectral bands is tuned in $\{2,3,4,5\}$. The hyperparameters $\lambda$ and $\eta$ are tuned in $\{10^{-1},10^{-2},10^{-3},10^{-4}\}$, and $\gamma$ is tuned in $\{1.0,10^{-1},10^{-2},10^{-3}\}$. Hyperparameters are selected by validation Recall@20; training uses at most 300 epochs with patience 20, a fixed missing-mask seed of 1225, and five training seeds $\{999, 2023, 2024, 2025, 2026\}$, with results averaged.

\subsection{Overall Performance}
\begin{figure}
    \centering
    \includegraphics[width=\linewidth]{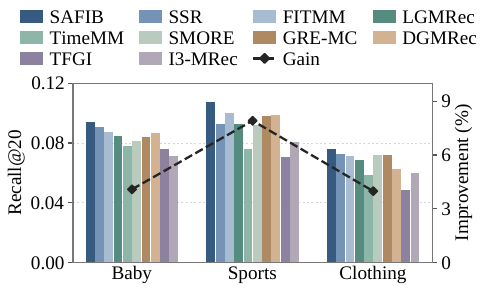}
    \caption{User cold-start performance comparison.}
    \label{fig:user-cold-start}
\end{figure}

The main performance comparison is summarized in Table~\ref{tab:overall}. We have the following key observations. (1) \textbf{SAFIB consistently achieves the best performance across all datasets and evaluation metrics}. Compared with ID-only collaborative filtering methods, SAFIB obtains substantial improvements, showing that multimodal information remains valuable even in incomplete-modality settings. More importantly, SAFIB also outperforms strong multimodal and missing modality-aware baselines. These results demonstrate the effectiveness of modeling missing modality recommendation in the spectral space. (2) \textbf{Effectiveness in alleviating the user cold-start problem}. As shown in Figure~\ref{fig:user-cold-start}, SAFIB consistently performs best for users with at most five training interactions. This suggests that spectral masking and adaptive fusion enable superior generalization. (3) \textbf{Impact of spectral adaptive fusion and information bottleneck regularization}. The improvement over SSR highlights the importance of adaptive band weighting and capacity control in preserving informative components and suppressing cross-modal noise.

\subsection{Ablation Study}
\begin{table}[t]
\centering
\small
\setlength{\tabcolsep}{1.5pt}
\begin{tabular}{@{}lcccccc@{}}
\toprule
\textbf{Model} & \multicolumn{2}{c}{\textbf{Baby}} & \multicolumn{2}{c}{\textbf{Sports}} & \multicolumn{2}{c}{\textbf{Clothing}} \\
 & R@20 & N@20 & R@20 & N@20 & R@20 & N@20 \\
\midrule
w/o SBM & 0.0925 & 0.0401 & 0.1057 & 0.0468 & 0.0754 & 0.0340 \\
w/o AF & 0.0725 & 0.0311 & 0.0784 & 0.0339 & 0.0554 & 0.0234 \\
w/o IB & 0.0849 & 0.0365 & 0.0947 & 0.0426 & 0.0629 & 0.0288 \\
w/o Align & 0.0932 & 0.0401 & 0.1065 & 0.0478 & 0.0756 & 0.0333 \\
\midrule
SAFIB & \textbf{0.0940} & \textbf{0.0406} & \textbf{0.1074} & \textbf{0.0484} & \textbf{0.0763} & \textbf{0.0345} \\
\bottomrule
\end{tabular}
\caption{Ablation study of SAFIB on three datasets.}
\label{tab:ablation}
\end{table}

Table~\ref{tab:ablation} evaluates four variants: w/o SBM removes spectral band masking and its consistency objective; w/o AF replaces adaptive fusion with naive averaging; w/o IB removes the information bottleneck regularizer; and w/o Align removes cross-modal spectral alignment. Across all three datasets, SAFIB consistently outperforms every variant, confirming the effectiveness of all components. The substantially larger drops caused by w/o AF and w/o IB demonstrate that adaptive band weighting and capacity control are central to robust spectral fusion. In particular, naive averaging cannot distinguish bands with different reliability, while removing the information bottleneck may allow redundant or noisy components to be excessively amplified. Although w/o SBM and w/o Align cause smaller declines, their consistent degradation verifies that band-level consistency training and cross-modal alignment provide complementary robustness under modality missingness.

\subsection{Robustness under Modality Missingness}
\begin{figure}[t]
    \centering
    \includegraphics[width=\linewidth]{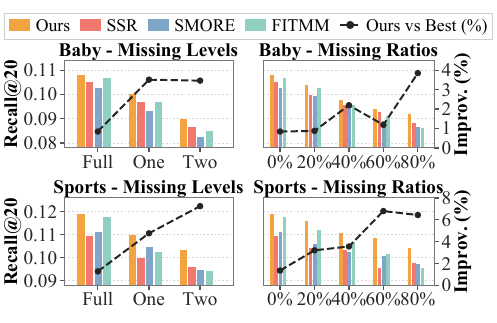}
    \caption{Robustness under different missing modality settings.}
    \label{fig:missing-setting}
\end{figure}
\paragraph{Performance at Different Missing Modality Levels}
Figure~\ref{fig:missing-setting} compares SAFIB with the baselines under settings with complete modalities, one missing modality, and two missing modalities. SAFIB consistently outperforms all baselines on both Baby and Sports across these settings, demonstrating that its effectiveness is not limited to a particular modality-availability pattern. Even as modality information becomes increasingly incomplete, SAFIB preserves useful recommendation signals and maintains strong performance, validating its robustness to different levels of modality availability. These results suggest that spectral masking and adaptive fusion can exploit complementary evidence when only part of the content is available, while capacity control prevents excessive reliance on a small set of spectral components.
\paragraph{Performance under Varying Missing Ratios}
We further vary the proportion of items affected by missing modalities from 0\% to 80\% to evaluate robustness against dataset-level modality incompleteness. As shown in Figure~\ref{fig:missing-setting}, SAFIB consistently outperforms all baselines on both datasets, maintaining its advantage under moderate and severe missing ratios. These results demonstrate its robustness across varying corruption levels.

\subsection{Hyperparameter Study}
\begin{figure}[t]
    \centering
    \includegraphics[width=\linewidth]{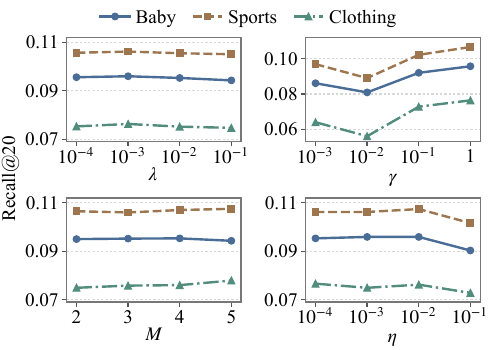}
    \caption{Hyperparameter sensitivity analysis of SAFIB.}
    \label{fig:hyper-parameter}
\end{figure}
We vary $\lambda$, $\gamma$, $\eta$, and $M$ individually while fixing the remaining settings. Figure~\ref{fig:hyper-parameter} shows that SAFIB is generally stable across the tested values. Performance is competitive around $\lambda=10^{-3}$, indicating that a moderate consistency constraint improves robustness without over-regularizing the masked spectral branch. Increasing $\gamma$ generally improves performance, especially on Sports and Clothing, which supports the benefit of controlling excessive spectral capacity under modality missingness. Performance varies little for $M=2$ to $5$, suggesting limited sensitivity to the spectral decomposition granularity. For $\eta$, performance is best around $10^{-2}$, whereas an overly large value degrades performance. This indicates that cross-modal alignment is helpful but should complement rather than dominate the recommendation objective. Moreover, Baby exhibits relatively flat curves across most settings, whereas Sports and Clothing are more sensitive to $\gamma$ and $\eta$. This suggests that datasets with greater spectral heterogeneity require more careful capacity control and cross-modal alignment.

\section{Conclusion}

In this paper, we proposed SAFIB, which reformulates incomplete
multimodal recommendation as robust representation learning in
the spectral space. SAFIB adaptively regulates spectral information
capacity to emphasize informative components while limiting
cross-modal noise propagation and amplification. Experiments on
three real-world datasets demonstrate that SAFIB consistently
outperforms strong multimodal and missing modality-aware baselines.
Further evaluations demonstrate its effectiveness in alleviating
user cold-start and maintaining robust performance across
different missing modality levels and ratios.

\section*{Acknowledgments}

This study was partially funded by the National Natural Science Foundation of China (62502340, 72471165), the Natural Science Foundation of Anhui Province (2408085MF152, 2508085MF176), Frontiers Cultivation Program of Tianjin University Interdisciplinary Center and Strategic Leading Special Project of Tianjin University.

\begin{small}
\bibliography{aaai2027}

@inproceedings{hanModalityMatchesModality2022,
  title = {Modality {{Matches Modality}}: {{Pretraining Modality-Disentangled Item Representations}} for {{Recommendation}}},
  author = {Han, Tengyue and Wang, Pengfei and Niu, Shaozhang and Li, Chenliang},
  booktitle = {Proceedings of the {{ACM Web Conference}} 2022},
  pages = {2058--2066},
  year = 2022,
  month = apr,
  publisher = {ACM},
  address = {Virtual Event, Lyon France},
  doi = {10.1145/3485447.3512079},
  isbn = {978-1-4503-9096-5}
}

@inproceedings{yangReviewbasedMultiintentionContrastive2023,
  title = {Review-Based {{Multi-intention Contrastive Learning}} for {{Recommendation}}},
  author = {Yang, Wei and Huo, Tengfei and Liu, Zhiqiang and Lu, Chi},
  booktitle = {Proceedings of the 46th {{International ACM SIGIR Conference}} on {{Research}} and {{Development}} in {{Information Retrieval}}},
  series = {{{SIGIR}} '23},
  pages = {2339--2343},
  year = 2023,
  month = jul,
  publisher = {Association for Computing Machinery},
  address = {New York, NY, USA},
  doi = {10.1145/3539618.3592053},
  isbn = {978-1-4503-9408-6}
}

@misc{zhouComprehensiveSurveyMultimodal2023,
  title = {A {{Comprehensive Survey}} on {{Multimodal Recommender Systems}}: {{Taxonomy}}, {{Evaluation}}, and {{Future Directions}}},
  author = {Zhou, Hongyu and Zhou, Xin and Zeng, Zhiwei and Zhang, Lingzi and Shen, Zhiqi},
  number = {arXiv:2302.04473},
  year = 2023,
  month = feb,
  publisher = {arXiv},
  doi = {10.48550/arXiv.2302.04473},
  eprint = {2302.04473},
  archiveprefix = {arXiv},
  primaryclass = {cs.IR}
}

@inproceedings{heClickThroughRatePrediction2021,
  title = {Click-{{Through Rate Prediction}} with {{Multi-Modal Hypergraphs}}},
  author = {He, Li and Chen, Hongxu and Wang, Dingxian and Jameel, Shoaib and Yu, Philip and Xu, Guandong},
  booktitle = {Proceedings of the 30th {{ACM International Conference}} on {{Information}} \& {{Knowledge Management}}},
  series = {{{CIKM}} '21},
  pages = {690--699},
  year = 2021,
  month = oct,
  publisher = {Association for Computing Machinery},
  address = {New York, NY, USA},
  doi = {10.1145/3459637.3482327},
  isbn = {978-1-4503-8446-9}
}

@article{deldjooRecommenderSystemsLeveraging2020,
  title = {Recommender {{Systems Leveraging Multimedia Content}}},
  author = {Deldjoo, Yashar and Schedl, Markus and Cremonesi, Paolo and Pasi, Gabriella},
  journal = {ACM Computing Surveys (CSUR)},
  volume = {53},
  number = {5},
  pages = {106:1--106:38},
  year = 2020,
  month = sep,
  doi = {10.1145/3407190},
  issn = {0360-0300}
}

@inproceedings{liuSemanticGuidedFeatureDistillation2023,
  title = {Semantic-{{Guided Feature Distillation}} for {{Multimodal Recommendation}}},
  author = {Liu, Fan and Chen, Huilin and Cheng, Zhiyong and Nie, Liqiang and Kankanhalli, Mohan},
  booktitle = {Proceedings of the 31st {{ACM International Conference}} on {{Multimedia}}},
  series = {{{MM}} '23},
  pages = {6567--6575},
  year = 2023,
  month = oct,
  publisher = {Association for Computing Machinery},
  address = {New York, NY, USA},
  doi = {10.1145/3581783.3611886},
  isbn = {979-8-4007-0108-5}
}

@misc{wangGenerativeRecommendationNextgeneration2024,
  title = {Generative {{Recommendation}}: {{Towards Next-generation Recommender Paradigm}}},
  author = {Wang, Wenjie and Lin, Xinyu and Feng, Fuli and He, Xiangnan and Chua, Tat-Seng},
  number = {arXiv:2304.03516},
  year = 2024,
  month = feb,
  publisher = {arXiv},
  doi = {10.48550/arXiv.2304.03516},
  eprint = {2304.03516},
  archiveprefix = {arXiv},
  primaryclass = {cs.IR}
}

@inproceedings{weiLightGTLightGraph2023,
  title = {{{LightGT}}: {{A Light Graph Transformer}} for {{Multimedia Recommendation}}},
  author = {Wei, Yinwei and Liu, Wenqi and Liu, Fan and Wang, Xiang and Nie, Liqiang and Chua, Tat-Seng},
  booktitle = {Proceedings of the 46th {{International ACM SIGIR Conference}} on {{Research}} and {{Development}} in {{Information Retrieval}}},
  series = {{{SIGIR}} '23},
  pages = {1508--1517},
  year = 2023,
  month = jul,
  publisher = {Association for Computing Machinery},
  address = {New York, NY, USA},
  doi = {10.1145/3539618.3591716},
  isbn = {978-1-4503-9408-6}
}

@inproceedings{liGeneratingFairnessModalityDiffused2025,
  title = {Generating with {{Fairness}}: {{A Modality-Diffused Counterfactual Framework}} for {{Incomplete Multimodal Recommendations}}},
  author = {Li, Jin and Wang, Shoujin and Zhang, Qi and Yu, Shui and Chen, Fang},
  booktitle = {Proceedings of the {{ACM}} on {{Web Conference}} 2025},
  series = {{{WWW}} '25},
  pages = {2787--2798},
  year = 2025,
  month = apr,
  publisher = {Association for Computing Machinery},
  address = {New York, NY, USA},
  doi = {10.1145/3696410.3714606},
  isbn = {979-8-4007-1274-6}
}

@inproceedings{malitestaWeReallyNeed2024,
  title = {Do {{We Really Need}} to {{Drop Items}} with {{Missing Modalities}} in {{Multimodal Recommendation}}?},
  author = {Malitesta, Daniele and Rossi, Emanuele and Pomo, Claudio and Di Noia, Tommaso and Malliaros, Fragkiskos D.},
  booktitle = {Proceedings of the 33rd {{ACM International Conference}} on {{Information}} and {{Knowledge Management}}},
  series = {{{CIKM}} '24},
  pages = {3943--3948},
  year = 2024,
  month = oct,
  publisher = {Association for Computing Machinery},
  address = {New York, NY, USA},
  doi = {10.1145/3627673.3679898},
  isbn = {979-8-4007-0436-9}
}

@inproceedings{kimDisentanglingGeneratingModalities2025,
  title = {Disentangling and {{Generating Modalities}} for {{Recommendation}} in {{Missing Modality Scenarios}}},
  author = {Kim, Jiwan and Kang, Hongseok and Kim, Sein and Kim, Kibum and Park, Chanyoung},
  booktitle = {Proceedings of the 48th {{International ACM SIGIR Conference}} on {{Research}} and {{Development}} in {{Information Retrieval}}},
  series = {{{SIGIR}} '25},
  pages = {1820--1829},
  year = 2025,
  month = jul,
  publisher = {Association for Computing Machinery},
  address = {New York, NY, USA},
  doi = {10.1145/3726302.3729953},
  isbn = {979-8-4007-1592-1}
}

@inproceedings{baiMultimodalityInvariantLearning2024,
  title = {Multimodality {{Invariant Learning}} for {{Multimedia-Based New Item Recommendation}}},
  author = {Bai, Haoyue and Wu, Le and Hou, Min and Cai, Miaomiao and He, Zhuangzhuang and Zhou, Yuyang and Hong, Richang and Wang, Meng},
  booktitle = {Proceedings of the 47th {{International ACM SIGIR Conference}} on {{Research}} and {{Development}} in {{Information Retrieval}}},
  series = {{{SIGIR}} '24},
  pages = {677--686},
  year = 2024,
  month = jul,
  publisher = {Association for Computing Machinery},
  address = {New York, NY, USA},
  doi = {10.1145/3626772.3658596},
  isbn = {979-8-4007-0431-4}
}

@inproceedings{chenI3MRecInvariantLearning2025,
  title = {{I$^3$-MRec}: Invariant Learning with Information Bottleneck for Incomplete Modality Recommendation},
  author = {Chen, Huilin and Cai, Miaomiao and Liu, Fan and Cheng, Zhiyong and Hong, Richang and Wang, Meng},
  booktitle = {Proceedings of the 33rd {{ACM International Conference}} on {{Multimedia}}},
  pages = {6133--6142},
  year = 2025,
  month = oct,
  doi = {10.1145/3746027.3755410}
}

@inproceedings{ganhorMultimodalSingleBranchEmbedding2024,
  title = {A {{Multimodal Single-Branch Embedding Network}} for {{Recommendation}} in {{Cold-Start}} and {{Missing Modality Scenarios}}},
  author = {Ganh{\"o}r, Christian and Moscati, Marta and Hausberger, Anna and Nawaz, Shah and Schedl, Markus},
  booktitle = {18th {{ACM Conference}} on {{Recommender Systems}}},
  pages = {1290--1295},
  year = 2024,
  month = oct,
  doi = {10.1145/3640457.3688009},
  eprint = {2409.17864},
  archiveprefix = {arXiv},
  primaryclass = {cs.IR}
}

@inproceedings{linContrastiveIntraInterModality2023,
  title = {Contrastive {{Intra-}} and {{Inter-Modality Generation}} for {{Enhancing Incomplete Multimedia Recommendation}}},
  author = {Lin, Zhenghong and Tan, Yanchao and Zhan, Yunfei and Liu, Weiming and Wang, Fan and Chen, Chaochao and Wang, Shiping and Yang, Carl},
  booktitle = {Proceedings of the 31st {{ACM International Conference}} on {{Multimedia}}},
  pages = {6234--6242},
  year = 2023,
  month = oct,
  publisher = {ACM},
  address = {Ottawa ON Canada},
  doi = {10.1145/3581783.3612362},
  isbn = {979-8-4007-0108-5}
}

@inproceedings{liRobustMultimodalRecommendation2026,
  title = {Robust {{Multimodal Recommendation}} via {{Graph Retrieval-Enhanced Modality Completion}}},
  author = {Li, Yuan and Hu, Jun and Jiang, Jiaxin and Hooi, Bryan and He, Bingsheng},
  booktitle = {Proceedings of the 49th International ACM SIGIR Conference on Research and Development in Information Retrieval},
  series = {{{SIGIR}} '26},
  pages = {946--957},
  year = 2026,
  month = jul,
  publisher = {Association for Computing Machinery},
  address = {New York, NY, USA},
  doi = {10.1145/3805712.3809607},
  isbn = {979-8-4007-2599-9}
}

@misc{malitestaDealingMissingModalities2024,
  title = {Dealing with {{Missing Modalities}} in {{Multimodal Recommendation}}: A {{Feature Propagation-based Approach}}},
  author = {Malitesta, Daniele and Rossi, Emanuele and Pomo, Claudio and Malliaros, Fragkiskos D. and Di Noia, Tommaso},
  number = {arXiv:2403.19841},
  year = 2024,
  month = mar,
  publisher = {arXiv},
  doi = {10.48550/arXiv.2403.19841},
  eprint = {2403.19841},
  archiveprefix = {arXiv}
}

@inproceedings{parthasarathyTrainingStrategiesHandle2021,
  title = {Training {{Strategies}} to {{Handle Missing Modalities}} for {{Audio-Visual Expression Recognition}}},
  author = {Parthasarathy, Srinivas and Sundaram, Shiva},
  booktitle = {Companion {{Publication}} of the 2020 {{International Conference}} on {{Multimodal Interaction}}},
  series = {{{ICMI}} '20 {{Companion}}},
  pages = {400--404},
  year = 2021,
  month = dec,
  publisher = {Association for Computing Machinery},
  address = {New York, NY, USA},
  doi = {10.1145/3395035.3425202},
  isbn = {978-1-4503-8002-7}
}

@article{guoLGMRecLocalGlobal2024,
  title = {{{LGMRec}}: {{Local}} and {{Global Graph Learning}} for {{Multimodal Recommendation}}},
  author = {Guo, Zhiqiang and Li, Jianjun and Li, Guohui and Wang, Chaoyang and Shi, Si and Ruan, Bin},
  journal = {Proceedings of the AAAI Conference on Artificial Intelligence},
  volume = {38},
  number = {8},
  pages = {8454--8462},
  year = 2024,
  month = mar,
  doi = {10.1609/aaai.v38i8.28688},
  issn = {2374-3468}
}

@article{heVBPRVisualBayesian2016,
  title = {{{VBPR}}: {{Visual Bayesian Personalized Ranking}} from {{Implicit Feedback}}},
  author = {He, Ruining and McAuley, Julian},
  journal = {Proceedings of the AAAI Conference on Artificial Intelligence},
  volume = {30},
  number = {1},
  year = 2016,
  month = feb,
  doi = {10.1609/aaai.v30i1.9973},
  issn = {2374-3468}
}

@article{taoSelfSupervisedLearningMultimedia2023,
  title = {Self-{{Supervised Learning}} for {{Multimedia Recommendation}}},
  author = {Tao, Zhulin and Liu, Xiaohao and Xia, Yewei and Wang, Xiang and Yang, Lifang and Huang, Xianglin and Chua, Tat-Seng},
  journal = {IEEE Transactions on Multimedia},
  volume = {25},
  pages = {5107--5116},
  year = 2023,
  doi = {10.1109/TMM.2022.3187556},
  issn = {1941-0077}
}

@inproceedings{weiGraphRefinedConvolutionalNetwork2020,
  title = {Graph-{{Refined Convolutional Network}} for {{Multimedia Recommendation}} with {{Implicit Feedback}}},
  author = {Wei, Yinwei and Wang, Xiang and Nie, Liqiang and He, Xiangnan and Chua, Tat-Seng},
  booktitle = {Proceedings of the 28th {{ACM International Conference}} on {{Multimedia}}},
  pages = {3541--3549},
  year = 2020,
  month = oct,
  publisher = {ACM},
  address = {Seattle WA USA},
  doi = {10.1145/3394171.3413556},
  isbn = {978-1-4503-7988-5}
}

@inproceedings{weiMMGCNMultimodalGraph2019,
  title = {{{MMGCN}}: {{Multi-modal Graph Convolution Network}} for {{Personalized Recommendation}} of {{Micro-video}}},
  author = {Wei, Yinwei and Wang, Xiang and Nie, Liqiang and He, Xiangnan and Hong, Richang and Chua, Tat-Seng},
  booktitle = {Proceedings of the 27th {{ACM International Conference}} on {{Multimedia}}},
  pages = {1437--1445},
  year = 2019,
  month = oct,
  publisher = {ACM},
  address = {Nice France},
  doi = {10.1145/3343031.3351034},
  isbn = {978-1-4503-6889-6}
}

@inproceedings{zhouBootstrapLatentRepresentations2023,
  title = {Bootstrap {{Latent Representations}} for {{Multi-modal Recommendation}}},
  author = {Zhou, Xin and Zhou, Hongyu and Liu, Yong and Zeng, Zhiwei and Miao, Chunyan and Wang, Pengwei and You, Yuan and Jiang, Feijun},
  booktitle = {Proceedings of the {{ACM Web Conference}} 2023},
  pages = {845--854},
  year = 2023,
  month = apr,
  publisher = {ACM},
  address = {Austin TX USA},
  doi = {10.1145/3543507.3583251},
  isbn = {978-1-4503-9416-1}
}

@inproceedings{zhangMiningLatentStructures2021,
  title = {Mining {{Latent Structures}} for {{Multimedia Recommendation}}},
  author = {Zhang, Jinghao and Zhu, Yanqiao and Liu, Qiang and Wu, Shu and Wang, Shuhui and Wang, Liang},
  booktitle = {Proceedings of the 29th {{ACM International Conference}} on {{Multimedia}}},
  series = {{{MM}} '21},
  pages = {3872--3880},
  year = 2021,
  month = oct,
  publisher = {Association for Computing Machinery},
  address = {New York, NY, USA},
  doi = {10.1145/3474085.3475259},
  isbn = {978-1-4503-8651-7}
}

@inproceedings{heLightGCNSimplifyingPowering2020a,
  title = {{{LightGCN}}: {{Simplifying}} and {{Powering Graph Convolution Network}} for {{Recommendation}}},
  author = {He, Xiangnan and Deng, Kuan and Wang, Xiang and Li, Yan and Zhang, Yongdong and Wang, Meng},
  booktitle = {Proceedings of the 43rd International ACM SIGIR Conference on Research and Development in Information Retrieval},
  series = {{{SIGIR}} '20},
  pages = {639--648},
  year = 2020,
  month = jul,
  publisher = {Association for Computing Machinery},
  address = {New York, NY, USA},
  doi = {10.1145/3397271.3401063},
  isbn = {978-1-4503-8016-4}
}

@inproceedings{yangFITMMAdaptiveFrequencyAware2025,
  title = {{{FITMM}}: {{Adaptive Frequency-Aware Multimodal Recommendation}} via {{Information-Theoretic Representation Learning}}},
  author = {Yang, Wei and Zhong, Rui and Chen, Yiqun and Li, Shixuan and Ping, Heng and Lu, Chi and Jiang, Peng},
  booktitle = {Proceedings of the 33rd {{ACM International Conference}} on {{Multimedia}}},
  pages = {6193--6202},
  year = 2025,
  month = oct,
  publisher = {ACM},
  address = {Dublin Ireland},
  doi = {10.1145/3746027.3755540},
  isbn = {979-8-4007-2035-2}
}

@inproceedings{yangStructuredSpectralReasoning2025,
  title = {Structured {{Spectral Reasoning}} for {{Frequency-Adaptive Multimodal Recommendation}}},
  author = {Yang, Wei and Zhong, Rui and Chen, Yiqun and Lu, Chi and Jiang, Peng},
  booktitle = {Advances in Neural Information Processing Systems},
  volume = {38},
  url = {https://neurips.cc/virtual/2025/poster/115643},
  year = 2025,
  month = dec
}

@inproceedings{linGUMEGraphsUser2024,
  title = {{{GUME}}: {{Graphs}} and {{User Modalities Enhancement}} for {{Long-Tail Multimodal Recommendation}}},
  author = {Lin, Guojiao and Zhen, Meng and Wang, Dongjie and Long, Qingqing and Zhou, Yuanchun and Xiao, Meng},
  booktitle = {Proceedings of the 33rd {{ACM International Conference}} on {{Information}} and {{Knowledge Management}}},
  pages = {1400--1409},
  year = 2024,
  month = oct,
  publisher = {ACM},
  address = {Boise ID USA},
  doi = {10.1145/3627673.3679620},
  isbn = {979-8-4007-0436-9}
}

@inproceedings{weiMultiModalSelfSupervisedLearning2023,
  title = {Multi-{{Modal Self-Supervised Learning}} for {{Recommendation}}},
  author = {Wei, Wei and Huang, Chao and Xia, Lianghao and Zhang, Chuxu},
  booktitle = {Proceedings of the {{ACM Web Conference}} 2023},
  pages = {790--800},
  year = 2023,
  month = apr,
  publisher = {ACM},
  address = {Austin TX USA},
  doi = {10.1145/3543507.3583206},
  isbn = {978-1-4503-9416-1}
}

@inproceedings{zhouMMRecSimplifyingMultimodal2023,
  title = {{{MMRec}}: {{Simplifying Multimodal Recommendation}}},
  author = {Zhou, Xin},
  booktitle = {{{ACM Multimedia Asia Workshops}}},
  pages = {1--2},
  year = 2023,
  month = dec,
  publisher = {ACM},
  address = {Tainan Taiwan},
  doi = {10.1145/3611380.3628561},
  isbn = {979-8-4007-0326-3}
}

@inproceedings{rendleBPRBayesianPersonalized,
  title = {{BPR}: Bayesian Personalized Ranking from Implicit Feedback},
  author = {Rendle, Steffen and Freudenthaler, Christoph and Gantner, Zeno and {Schmidt-Thieme}, Lars},
  booktitle = {Proceedings of the Twenty-Fifth Conference on Uncertainty in Artificial Intelligence},
  pages = {452--461},
  year = 2009,
  publisher = {AUAI Press}
}

@misc{zhouLayerrefinedGraphConvolutional2022,
  title = {Layer-Refined {{Graph Convolutional Networks}} for {{Recommendation}}},
  author = {Zhou, Xin and Lin, Donghui and Liu, Yong and Miao, Chunyan},
  number = {arXiv:2207.11088},
  year = 2022,
  month = nov,
  publisher = {arXiv},
  doi = {10.48550/arXiv.2207.11088},
  eprint = {2207.11088},
  archiveprefix = {arXiv},
  primaryclass = {cs.IR}
}

@inproceedings{ongSpectrumbasedModalityRepresentation2025,
  title = {Spectrum-Based {{Modality Representation Fusion Graph Convolutional Network}} for {{Multimodal Recommendation}}},
  author = {Ong, Rongqing Kenneth and Khong, Andy W. H.},
  booktitle = {Proceedings of the {{Eighteenth ACM International Conference}} on {{Web Search}} and {{Data Mining}}},
  pages = {773--781},
  year = 2025,
  month = mar,
  doi = {10.1145/3701551.3703561},
  eprint = {2412.14978},
  archiveprefix = {arXiv},
  primaryclass = {cs.IR}
}

@article{wangDualGNNDualGraph2023,
  title = {{{DualGNN}}: {{Dual Graph Neural Network}} for {{Multimedia Recommendation}}},
  author = {Wang, Qifan and Wei, Yinwei and Yin, Jianhua and Wu, Jianlong and Song, Xuemeng and Nie, Liqiang},
  journal = {IEEE Transactions on Multimedia},
  volume = {25},
  pages = {1074--1084},
  year = 2023,
  doi = {10.1109/TMM.2021.3138298},
  issn = {1941-0077}
}

@inproceedings{zhouTaleTwoGraphs2023,
  title = {A {{Tale}} of {{Two Graphs}}: {{Freezing}} and {{Denoising Graph Structures}} for {{Multimodal Recommendation}}},
  author = {Zhou, Xin and Shen, Zhiqi},
  booktitle = {Proceedings of the 31st {{ACM International Conference}} on {{Multimedia}}},
  pages = {935--943},
  year = 2023,
  month = oct,
  publisher = {ACM},
  address = {Ottawa ON Canada},
  doi = {10.1145/3581783.3611943},
  isbn = {979-8-4007-0108-5}
}

@inproceedings{yuMultiViewGraphConvolutional2023,
  title = {Multi-{{View Graph Convolutional Network}} for {{Multimedia Recommendation}}},
  author = {Yu, Penghang and Tan, Zhiyi and Lu, Guanming and Bao, Bing-Kun},
  booktitle = {Proceedings of the 31st {{ACM International Conference}} on {{Multimedia}}},
  pages = {6576--6585},
  year = 2023,
  month = oct,
  publisher = {ACM},
  address = {Ottawa ON Canada},
  doi = {10.1145/3581783.3613915},
  isbn = {979-8-4007-0108-5}
}

@inproceedings{paszkePyTorchImperativeStyle2019,
  title = {{{PyTorch}}: {{An Imperative Style}}, {{High-Performance Deep Learning Library}}},
  author = {Paszke, Adam and Gross, Sam and Massa, Francisco and Lerer, Adam and Bradbury, James and Chanan, Gregory and Killeen, Trevor and Lin, Zeming and Gimelshein, Natalia and Antiga, Luca and Desmaison, Alban and Kopf, Andreas and Yang, Edward and DeVito, Zachary and Raison, Martin and Tejani, Alykhan and Chilamkurthy, Sasank and Steiner, Benoit and Fang, Lu and Bai, Junjie and Chintala, Soumith},
  booktitle = {Advances in {{Neural Information Processing Systems}}},
  volume = {32},
  year = 2019,
  publisher = {Curran Associates, Inc.}
}

@misc{kingmaAdamMethodStochastic2017,
  title = {Adam: {{A Method}} for {{Stochastic Optimization}}},
  author = {Kingma, Diederik P. and Ba, Jimmy},
  number = {arXiv:1412.6980},
  year = 2017,
  month = jan,
  publisher = {arXiv},
  doi = {10.48550/arXiv.1412.6980},
  eprint = {1412.6980},
  archiveprefix = {arXiv},
  primaryclass = {cs.LG}
}

@article{malitestaTrainingFreeGraph2026,
  author  = {Malitesta, Daniele and Rossi, Emanuele and Pomo, Claudio and Di Noia, Tommaso and Malliaros, Fragkiskos D.},
  title   = {Training-free Graph-based Imputation of Missing Modalities in Multimodal Recommendation},
  journal = {IEEE Transactions on Knowledge and Data Engineering},
  year    = {2026},
  note    = {Accepted for publication},
  eprint  = {2602.17354},
  archivePrefix = {arXiv},
  primaryClass  = {cs.IR}
}

@inproceedings{yangTimeMMTimeasOperator2026,
  title     = {{TimeMM}: {Time-as-Operator} Spectral Filtering for Dynamic Multimodal Recommendation},
  author    = {Yang, Wei and Zhong, Rui and Lin, Zihan and Wang, Xiaodan
               and Chen, Cheng and Ren, Huan and Hu, Yao},
  booktitle = {Proceedings of the 49th International ACM SIGIR Conference on Research and Development in Information Retrieval},
  pages     = {2230--2241},
  year      = {2026},
  publisher = {ACM},
  doi       = {10.1145/3805712.3809616}
}

@article{zhao2026rational,
  author  = {Zhao, Hongke and Zhao, Chuang and Wu, Runze and Ge, Yong},
  title   = {Rational or Emotional? Next-Item Recommendations in Virtual Games
             via Disentangling Players' Needs},
  journal = {INFORMS Journal on Computing},
  year    = {2026},
  note    = {Advance online publication},
  doi     = {10.1287/ijoc.2025.1179}
}

@article{zhao2025collaborative,
  author  = {Zhao, Chuang and Su, Xing and He, Ming and Zhao, Hongke
             and Fan, Jianping and Li, Xiaomeng},
  title   = {Collaborative Knowledge Fusion: A Novel Method for Multi-Task
             Recommender Systems via {LLMs}},
  journal = {IEEE Transactions on Knowledge and Data Engineering},
  year    = {2025},
  volume  = {37},
  number  = {9},
  pages   = {5017--5033},
  doi     = {10.1109/TKDE.2025.3581706}
}

@article{zhang2025gdiffmae,
  author  = {Zhang, Lei and Chen, Zihao and Zhang, Wuji and Zhao, Hongke
             and Wu, Likang},
  title   = {{GDiffMAE}: Guided Diffusion Enhanced Mask Graph {AutoEncoder}
             for Recommendation},
  journal = {IEEE Transactions on Knowledge and Data Engineering},
  year    = {2025},
  volume  = {37},
  number  = {12},
  pages   = {7199--7212},
  doi     = {10.1109/TKDE.2025.3611270}
}

@inproceedings{guan2025attention,
  title={Attention Mechanisms Perspective: Exploring {LLM} Processing of Graph-Structured Data},
  author={Guan, Zhong and Wu, Likang and Zhao, Hongke and He, Ming and Fan, Jianping},
  booktitle={Proceedings of the 42nd International Conference on Machine Learning},
  series={Proceedings of Machine Learning Research},
  volume={267},
  pages={20612--20639},
  year={2025},
  publisher={PMLR}
}

@inproceedings{mao2024cross,
  title={Cross-reconstructed Augmentation for Dual-target Cross-domain Recommendation},
  author={Mao, Qingyang and Liu, Qi and Li, Zhi and Wu, Likang and Lv, Bing and Zhang, Zheng},
  booktitle={Proceedings of the 47th International ACM SIGIR Conference on Research and Development in Information Retrieval},
  pages={2352--2356},
  year={2024},
  publisher={ACM},
  doi={10.1145/3626772.3657902}
}

@inproceedings{liu2025multi,
  title={Multi-View Empowered Structural Graph Wordification for Language Models},
  author={Liu, Zipeng and Wu, Likang and He, Ming and Guan, Zhong and Zhao, Hongke and Feng, Nan},
  booktitle={Proceedings of the AAAI Conference on Artificial Intelligence},
  volume={39},
  pages={24714--24722},
  year={2025},
  doi={10.1609/aaai.v39i23.34652}
}
\end{small}

\end{document}